\documentclass[aps,prmaterials,reprint,floatfix,superscriptaddress,longbibliography]{revtex4-2}
\usepackage{amsmath,amssymb,amsfonts}
\usepackage{graphicx}
\usepackage{bm}
\usepackage{booktabs}
\usepackage{array}
\usepackage{xcolor}
\usepackage{hyperref}
\hypersetup{colorlinks=true,linkcolor=blue,citecolor=blue,urlcolor=blue}

\newcommand{\sig}{\boldsymbol{\sigma}}
\newcommand{\btau}{\boldsymbol{\tau}}

\newcommand{\Ece}{\widehat E_{\rm CE}}

\begin{document}

\title{Diversity-Aware Genetic Sampling with Machine Learned Interatomic Potential Aided Generative Low-Energy Structure Search of Chemically Disordered Alloy}

\author{Suman Chabri}
\affiliation{Department of Metallurgy and Materials Engineering, Indian Institute of Engineering Science and Technology Shibpur, Howrah, West Bengal 711103, India}

\author{Gautam Anand}
\affiliation{School of Materials Science and Technology, Indian Institute of Technology (BHU) Varanasi, Uttar Pradesh 221005, India}

\begin{abstract}
The vast configurational space of high-entropy alloys (HEAs) presents a fundamental challenge in identifying energetically favorable atomic arrangements and understanding the influence of local chemical ordering on alloy stability. Although machine-learned interatomic potentials (MLIPs) enable efficient evaluation of configurational energies at a substantially reduced computational cost compared with first-principles calculations, the combinatorial complexity of multicomponent alloys necessitates efficient configurational sampling strategies. In this work, we integrate a machine-learned tabulated Gaussian approximation potential (tabGAP) with a diversity-aware Genetic Algorithm-Based Atomistic Sampling Protocol (GAASP) to explore the potential energy landscape of a refractory MoNbTaVW high-entropy alloy. The proposed approach incorporates a novelty-based ranking criterion within a prescribed energy window, promoting configurational diversity while retaining the driving force toward energy minimization. Under equivalent computational budgets, diversity-aware GAASP achieves faster convergence toward low-energy configurations and identifies a greater number of symmetry-inequivalent low-energy structures compared with energy-only GAASP and random sampling. Furthermore, we investigate how the configurational sampling strategy influences the generative capability of variational autoencoders (VAEs) trained on the resulting datasets. The VAE trained on diversity-aware GAASP configurations exhibits a superior ability to generate previously unseen, compositionally constrained low-energy atomic arrangements, as confirmed through direct relaxation using the MLIP. Although the generated configurations do not surpass the lowest energy obtained during evolutionary sampling, they enhance the coverage of previously identified low-energy regions. These findings demonstrate that integrating diversity-aware evolutionary sampling with machine-learned interatomic potentials facilitates efficient exploration of complex configurational energy landscapes while producing informative training datasets for generative discovery in chemically disordered alloys.\end{abstract}

\maketitle

\section{Introduction}\label{sec:intro}

High-entropy alloys (HEAs) combine several principal elements, often in nearly equal
proportions~\cite{Yeh2004,Cantor2004,Miracle2017,George2019}. Even at fixed composition
and crystal structure, the probability of finding a particular species next to another
can differ from that expected for random occupation. Such chemical short-range order
(CSRO) changes the local environments sampled by defects and can influence mechanical
and transport properties~\cite{George2019,Ugwuegbu2026}. To understand which local
arrangements are energetically favorable, it is useful to identify a range of distinct
occupations close in energy to the lowest one found. A search that repeatedly recovers
the same minimum provides little information about this range.

For a substitutional alloy with $N$ labeled sites and prescribed populations
$N_\alpha$ of $M$ species, the number of possible occupations is
\begin{equation}\label{eq:omega}
\Omega=\frac{N!}{\prod_{\alpha=1}^{M}N_\alpha!},
\qquad \sum_{\alpha=1}^{M}N_\alpha=N .
\end{equation}
For an 128-site body-centered-cubic (BCC) MoNbTaVW supercell studied here,
the populations $\{26,26,26,25,25\}$ give $\Omega\approx2.44\times10^{85}$.
Crystal symmetry groups these occupations into equivalence
classes~\cite{Hart2008}. Each class contains at most 6144 occupations under the
supercell symmetry operations, leaving at least
$3.97\times10^{81}$ classes. Even after symmetry reduction, exhaustive relaxation
is impractical. The choice of which occupations to evaluate therefore determines
how much of the low-energy region a calculation can resolve.

Several established approaches address complementary aspects of alloy disorder.
Special quasirandom structures (SQS) reproduce selected correlation functions of
an ideal random alloy in a finite periodic cell~\cite{Zunger1990}. They provide a
reference for disorder, although matching random correlations can exclude the local
preferences that lower the energy. A cluster expansion expresses the configurational
energy in terms of interactions among groups of lattice sites~\cite{Sanchez1984}.
Combined with Monte Carlo sampling, it can describe temperature-dependent ordering.
As the number of species increases, fitting the growing set of possible interactions
requires careful selection of reference configurations. At the phase level, CALPHAD
uses assessed Gibbs energies to predict equilibria across compositions and
temperatures, with accuracy depending on the available thermodynamic
data~\cite{Chen2018}. Here we seek low-energy occupations on a prescribed lattice
at 0~K. Their energies alone cannot establish finite-temperature phase stability,
which also depends on configurational, vibrational, and other free-energy contributions.

An atomistic search requires both a way to evaluate a proposed occupation and a
rule for choosing the next one. Density functional theory (DFT) can resolve the
energetic effects of local chemistry and strain, but relaxing a given arrangement
does not systematically explore alternative assignments of species to
sites~\cite{Ikeda2026}. Machine-learning interatomic potentials (MLIPs) trained
on first-principles data make it feasible to relax many more candidates.
Their reliability depends on how well the training data represent the local
environments encountered during the search~\cite{Ikeda2026,Jacobs2025}.
Even with an efficient potential, each evaluation spent revisiting a familiar
arrangement reduces the budget available to explore others.

Global search methods differ in how they generate alternatives. Examples include
\emph{ab initio} random structure searching (AIRSS)~\cite{Pickard2011},
evolutionary crystal structure prediction (USPEX)~\cite{Glass2006},
particle-swarm optimization (CALYPSO)~\cite{Wang2010}, and minima
hopping~\cite{Goedecker2004}. For the fixed-lattice problem considered here,
the search can operate directly on chemical occupations. The Genetic Algorithm-Based
Atomistic Sampling Protocol (GAASP)~\cite{Anand2023} adapts evolutionary
optimization~\cite{Deaven1995} to this setting. Starting from random occupations,
the implementation used here selects parents, recombines their occupations, and
mutates offspring by exchanging species while preserving the required atom counts.

Ranking candidates solely by energy can favor closely related descendants of a
few parents. Novelty-based selection and multiobjective optimization provide ways
to retain population diversity~\cite{Lehman2011,Deb2002}. In our diversity-aware
variant, candidates compete on the basis of occupational differences within a
restricted energy window. This choice has two consequences. It affects which
low-energy symmetry classes the search visits, and it determines which examples
are available to a generative model trained on the resulting archive. Two searches
that reach similar minimum energies may therefore yield training sets of very
different value for subsequent discovery.

Variational autoencoders (VAEs) learn a probability distribution over latent
representations from which new structures can be
generated~\cite{Kingma2014,Higgins2017,Xie2022}. For a substitutional alloy, a
decoder can assign species to the sites of a common lattice while enforcing the
target composition. These constraints ensure a valid occupation, but they give
no guarantee that it is new or energetically favorable. A direct test of the
archive is therefore whether a VAE trained on it can propose previously unseen
symmetry classes that remain low in energy after relaxation.

We compare diversity-aware GAASP, energy-only GAASP, and uniform random sampling
at a common budget per method using the same MoNbTaVW
tabulated Gaussian approximation potential (tabGAP)~\cite{Byggmastar2021,tabGAPdata}.
We track how quickly each method reaches low energies, count the distinct symmetry
classes it discovers, and characterize the resulting archives through occupational
distances and CSRO. We then train a separate VAE of identical architecture on
each training set, enforce exact composition during decoding, and rank proposals
with a common pair cluster expansion. Finally, we relax the 150 highest-ranked
proposals from each model with tabGAP. This comparison tests whether preserving
diversity during the original search also increases the yield of new low-energy
configurations from the trained generator.

\section{Alloy model and configurational representation}\label{sec:representation}

As a proof-of-concept study, the target system is a 128-site, near-equiatomic MoNbTaVW configuration on a fixed
reference lattice: a $4\times4\times4$ body-centred-cubic supercell with lattice parameter
3.2848~\AA{} and cubic box 13.1392~\AA, periodic in three dimensions. A chemical
configuration is specified by an occupation vector
\begin{equation}
\label{eq:sigma}
\begin{aligned}
\sig^{(i)} &= \left(\sigma_1^{(i)},\ldots,\sigma_N^{(i)}\right),\\
\sigma_k^{(i)} &\in \{\mathrm{Mo, Nb, Ta, V, W}\},\\
\sum_{k=1}^{N}\delta_{\sigma_k^{(i)},\alpha} &= N_\alpha,\qquad \forall \alpha,
\end{aligned}
\end{equation}
with $\{N_\alpha\}=\{26,26,26,25,25\}$ for Mo, Nb, Ta, V and W respectively; 128 is not
divisible by five, so the composition is as close to equiatomic as the cell permits. The
index $i$ identifies a configuration, $k$ a lattice site, and $\alpha$ a chemical species.
For machine learning the one-hot encoding $X_{k\alpha}=\delta_{\sigma_k,\alpha}$ is used.
In the GAASP implementation~\cite{Anand2023} atomic coordinates and chemical-type labels
are stored in separate fixed-width formats; swapping changes chemical types at indexed
sites without altering site-coordinate records, and relaxation is performed by an external
workflow. The method is deliberately modular so that GAASP can be driven by \emph{ab
initio} calculations, classical potentials, or MLIPs. All comparisons of occupation vectors
therefore require a consistent site-indexing convention.
\\

All arrangements are represented on a common ordering of the $N$ reference lattice sites,
so that $\sigma_k^{(i)}$ identifies the species occupying reference site $k$ independent of
arbitrary atom identifiers. We verified this registration directly for the present data:
the stored coordinates of every configuration in all three scenarios match the reference
geometry to $0.000$~\AA, and the composition is exactly $\{26,26,26,25,25\}$ in all 27{,}300
records, so site index equals atom index throughout.
\\
The Hamming distance between occupation vectors on this indexed lattice,
\begin{equation}\label{eq:hamming}
d_H(\sig,\btau)=\frac{1}{N}\sum_{k=1}^{N}\bigl(1-\delta_{\sigma_k,\tau_k}\bigr),\qquad 0\le d_H\le1,
\end{equation}
quantifies site-wise chemical difference and is not invariant under crystallographic
operations, so symmetry-equivalent configurations can have nonzero $d_H$. Where counts of
\emph{distinct structures} are reported we therefore use canonical symmetry classes rather
than raw occupations: enumerating the integer metric rotations and lattice translations
that map the supercell onto itself yields 6144 site permutations, and a configuration is
fingerprinted by the lexicographically minimal element of its orbit. Two configurations
belong to the same symmetry class when these fingerprints agree. Hamming novelty is
retained as the ranking and acquisition descriptor, as in previous work, while
symmetry-class counting is used for all statements about how many distinct structures a
method found.
\\

The GAASP implementation permits $L$ disjoint groups of chemical types $\mathcal{A}_s$
($s=1,\ldots,L$) with $\mathcal{A}_s\cap\mathcal{A}_t=\varnothing$ for $s\ne t$. The
sublattice label $s(k)$ of site $k$ is inferred from the chemical type present in the
\emph{first input parent} and remains fixed; the occupation rule is
$\sigma_k\in\mathcal{A}_{s(k)}$. Only selected active sublattices change occupation during
mutation and reshuffling. The number of atoms of species $\alpha$ in sublattice $s$ is
\begin{equation}\label{eq:counts}
N_{s\alpha}(\sig)=\sum_{k:s(k)=s}\delta_{\sigma_k,\alpha},
\end{equation}
conserved exactly by within-sublattice exchanges, and with fixed sublattice populations
\begin{equation}\label{eq:omegaSL}
\Omega_{\mathrm{SL}}=\prod_{s=1}^{L}\frac{N_s!}{\prod_{\alpha\in\mathcal{A}_s}N_{s\alpha}!},\qquad N_s=\sum_{\alpha\in\mathcal{A}_s}N_{s\alpha}.
\end{equation}
The restricted space is generally a proper subset of the unrestricted space, so energies
found under different restrictions should not be read as differences in optimization
efficiency alone. For a single active sublattice, Eq.~\eqref{eq:omegaSL} reduces to
Eq.~\eqref{eq:omega}. The runs analysed here use a single active sublattice spanning all
128 sites, with all five species permitted on it, so the accessible space is the full
Eq.~\eqref{eq:omega}.

Energies were computed with LAMMPS~\cite{Plimpton1995} using the tabulated Gaussian
approximation potential (tabGAP) for Mo--Nb--Ta--V--W~\cite{Byggmastar2021,tabGAPdata}. 
The energy assigned to a decoration is the relaxed energy
\begin{equation}\label{eq:Erel}
E_{\rm rel}(\sig)=\min_{\mathbf{r},\mathbf{H}}U(\mathbf{r},\mathbf{H};\sig),\qquad f_{\max}=\max_i\bigl\|-\partial U/\partial\mathbf{r}_i\bigr\|,
\end{equation}
obtained with a fixed two-stage protocol, involving conjugate-gradient minimisation of atomic
positions at fixed cell, followed by isotropic zero-pressure cell relaxation with the same tolerances.
The protocol was held fixed across every energy reported in the present investigation. \\

\section{GAASP evolutionary search}\label{sec:gaasp}
The population at generation $g$ is $\mathcal{P}_g=\{\sig^{(i)}_g\}_{i=1}^{P}$ with
evaluated energies $E_i^{(g)}$. For the runs analysed here $N=128$, $P=100$, and
$g=0,\ldots,G$ with $G\ge90$ (Table~\ref{tab:settings}); all comparisons use $g\le90$. For a
fresh run the GAASP approach reads the spatial distribution of atoms and their corresponding energies. It is ensured that the  
energies must appear in exactly the parent order of
the atomic records, since mismatches invalidate parent--offspring energy differences from
the genetic algorithm cycle. Each selected parent is copied into an offspring buffer, mutated, and
written separately to an external workflow that evaluates energies. It is carried out to ensure the modular nature of GAASP which can be coupled with any energy calculator. 
The ``genetic algorithm'' in the present investigation refers to the population-based selection--mutation cycle rather than to recombination.
The $P$ ranked configurations are divided into $B$ groups of consecutive ranks,
and a roulette scheme with geometric factor $a=2$ favors well-ranked groups. To leading
order,
\begin{equation}\label{eq:roulette}
q_s\simeq 2^{-(s+1)}\quad(0\le s\le B-2),\qquad q_{B-1}\simeq 2^{-(B-1)},
\end{equation}
with $s=0$ the best group. Finite-integer roulette and avoidance of repeated within-group
selections cause minor deviations, so Eq.~\eqref{eq:roulette} expresses intended
group-level bias. Two parents are selected per offspring-pair evaluation but mutated
independently.

The elementary move exchanges unlike species at sites $a$ and $b$ on the same active
sublattice,
\begin{equation}\label{eq:swap}
\mathcal{M}_{ab}(\sig):\;(\sigma_a,\sigma_b)\mapsto(\sigma_b,\sigma_a),\quad s(a)=s(b),\;\sigma_a\ne\sigma_b,
\end{equation}
preserving all $N_{s\alpha}$. Each attempted exchange selects an active sublattice with
probability $\Pr(s)=N_s/\sum_{t\in\mathcal{A}_{\rm active}}N_t$.

The number $m$ of swaps per child is drawn from a mixture over intervals
$\mathcal{I}_1=[1,3]$, $\mathcal{I}_2=[4,10]$, $\mathcal{I}_3=[11,25]$ with
$\Pr(m\in\mathcal{I}_j)=w_j$ and uniform sampling within each interval. Under normal
operation $(w_1,w_2,w_3)=(0.65,0.30,0.05)$; if the best-ever energy has not improved for
$g_{\rm stall}=8$ generations the weights become $(0.40,0.40,0.20)$. A complementary
reshuffling operation is applied to the second offspring every $I_{\rm imm}=40$ pair
evaluations: a Fisher--Yates shuffle within each active sublattice, injecting large
rearrangements without forbidden cross-sublattice exchanges.

For child $c$ derived from parent $p$, with $\Delta E=E(\sig_c)-E(\sig_p)$,
\begin{equation}\label{eq:accept}
P_{\rm acc}(\Delta E,g)=\begin{cases}1,&\Delta E\le 0,\\ \exp[-\Delta E/\Theta(g)],&\Delta E>0,\end{cases}
\end{equation}
\begin{equation}\label{eq:anneal}
\Theta(g)=\Theta_0+\frac{g}{G}(\Theta_f-\Theta_0),
\end{equation}
with energies per cell. $\Theta$ is an optimization parameter, not $Nk_{\rm B}T$;
Eq.~\eqref{eq:accept} does not generate a canonical ensemble.

With $d_{ij}\equiv d_H(\sig^{(i)},\sig^{(j)})$ from Eq.~\eqref{eq:hamming}, the
within-population nearest-neighbor novelty is
\begin{equation}\label{eq:novelty}
D_i=\min_{j\ne i}d_{ij},
\end{equation}
which penalizes near-duplicates but does not certify distinct energetic basins. With
population-normalized energies
\begin{equation}\label{eq:enorm}
\widetilde E_i=\frac{E_i-E_{\min}}{E_{\max}-E_{\min}+\varepsilon},\qquad\varepsilon=10^{-12}~\mathrm{eV},
\end{equation}
the \emph{energy-only} rule sorts by $E_i$, while the \emph{diversity-aware} rule sorts by
\begin{equation}\label{eq:score}
S_i=\widetilde E_i-\lambda D_i\,\mathbb{I}(E_i\le E_{\min}+\Delta_w).
\end{equation}
Within the window, candidate $i$ outranks $j$ when
$\widetilde E_i-\widetilde E_j<\lambda(D_i-D_j)$; the window prevents highly unfavorable but
novel arrangements from gaining unbounded advantage. In both modes the current
minimum-energy candidate is forced to rank 0. Equation~\eqref{eq:score} is a scalarized
ranking, not a Pareto-dominance ranking or a Boltzmann weight. The two GAASP runs (Diversity-Aware and Energy-Only)
compared in Sec.~\ref{sec:res-efficiency} differ only in this ranking step.

The best configuration ever evaluated,
\begin{equation}\label{eq:best}
E_{\rm best}^{(g)}=\min\!\left[E_{\rm best}^{(g-1)},\min_{c\in\mathcal{C}_g}E(c)\right],
\end{equation}
where $\mathcal{C}_g$ includes children that fail acceptance, is stored with its structure
and reinserted if absent. Each generation stores ranked, coordinate-aligned energies and hence introducing \emph{elitism} \cite{Chakraborti2022} in the present sampling algorithm. 

\begin{table}[t]
\caption{\label{tab:settings}GAASP parameters for the MoNbTaVW runs analysed here.}
\begin{ruledtabular}
\footnotesize
\begin{tabular}{lll}
Parameter & Symbol & Value \\
\hline
Sites per configuration & $N$ & 128 \\
Species populations & $N_\alpha$ & 26/26/26/25/25 \\
Population size & $P$ & 100 \\
Generations analysed & $g$ & $0,\ldots,90$ \\
Matched budget & $K$ & 9100 records \\
Roulette groups & $B$ & 10 \\
Mutation intervals (swaps/child) & $\mathcal I_j$ & 1--3, 4--10, 11--25 \\
Normal mutation weights & $w_j$ & 0.65, 0.30, 0.05 \\
Stagnant mutation weights & $w_j$ & 0.40, 0.40, 0.20 \\
Stagnation threshold & $g_{\rm stall}$ & 8 generations \\
Immigrant interval & $I_{\rm imm}$ & 40 evaluated pairs \\
Anneal horizon & $G$ & 100 generations \\
Acceptance scale & $\Theta_0,\Theta_f$ & 0.60, 0.15~eV per cell \\
Novelty weighting & $\lambda$ & 0.20 \\
Novelty energy window & $\Delta_w$ & 1.00~eV per cell \\
\end{tabular}
\end{ruledtabular}
\end{table}

\section{Generative learning}\label{sec:vae}

A VAE~\cite{Kingma2014} maps the one-hot tensor $X$ to a Gaussian latent posterior and
reconstructs site-wise categorical probabilities:
\begin{equation}\label{eq:vae-enc}
q_\phi(\mathbf{z}|X)=\mathcal N\!\left[\bm\mu_\phi(X),\mathrm{diag}\,\bm\sigma^2_\phi(X)\right],\quad \mathbf z=\bm\mu_\phi+\bm\sigma_\phi\odot\bm\epsilon,
\end{equation}
\begin{equation}\label{eq:vae-dec}
p_{k\alpha}(\mathbf z)=\frac{\exp l_{k\alpha}(\mathbf z)}{\sum_{\beta}\exp l_{k\beta}(\mathbf z)},
\end{equation}
with the $\beta$-VAE objective~\cite{Higgins2017}
\begin{equation}\label{eq:vae-loss}
\mathcal L_{\rm VAE}=-\sum_{k,\alpha}X_{k\alpha}\ln p_{k\alpha}(\mathbf z)+\beta_{\rm KL}\,\tfrac12\sum_{m}\bigl[\mu_m^2+\sigma_m^2-\ln\sigma_m^2-1\bigr].
\end{equation}
One architecture is used throughout the scenario comparison: a $128\times5$ one-hot input
flattened to 640 units, encoder $640\to512\to256$ with ReLU activations, a 16-dimensional
Gaussian latent, and a decoder $16\to256\to512\to640$ reshaped to a site-wise softmax over
five species. Training uses Adam at a learning rate of $10^{-3}$, batch size 128, and
$\beta_{\rm KL}$ annealed linearly from 0 to 1 over the first 60 epochs, with early
stopping on validation loss (patience 40, maximum 300 epochs). The reconstruction term is
summed over sites and averaged over configurations, so losses are reported in nats per
configuration and the uninformative reference value is $N\ln M=128\ln 5=206.0$~nats.
\\

Independent site-wise argmax decoding can violate the composition constraint. Candidates
are therefore obtained from
\begin{equation}\label{eq:decode}
\sig^\ast=\arg\max_{\sig}\sum_k\ln p_{k,\sigma_k}(\mathbf z)\quad\text{s.t.}\quad\sum_k\delta_{\sigma_k,\alpha}=N_\alpha\ \ \forall\alpha,
\end{equation}
solved exactly as a linear assignment problem between the $N$ sites and the multiset of
$N$ species slots with the Hungarian algorithm~\cite{Kuhn1955}. Novelty is always computed
after enforcing composition and canonical site order.

For species $\alpha,\beta$ and neighbor shell $n$, the Warren--Cowley
parameter~\cite{Cowley1950} is
\begin{equation}\label{eq:wc}
\alpha_{\alpha\beta}^{(n)}=1-\frac{P_n(\beta|\alpha)}{c_\beta},
\end{equation}
where $P_n(\beta|\alpha)$ is the conditional probability of finding $\beta$ in shell $n$ of
$\alpha$ and $c_\beta$ the global concentration. Values near zero indicate random-like
mixing, negative values enrichment, positive values depletion. We evaluate shells
$n=1$ (8 neighbours at 2.8447~\AA) and $n=2$ (6 neighbours at 3.2848~\AA) from directed
shell edges on the canonical lattice, and summarise an ensemble by the like-pair order
parameter $\langle\alpha^{(1)}_{ii}\rangle$, the mean of the five diagonal terms.
\\

Since, GAASP descendants are highly correlated, random train/test splits overestimate
generalization. A single held-out set is therefore defined once and excluded from every
model-fitting pool in this work: generations 81--90 of each GAASP run together with the
last 1000 random configurations, 3000 structures in total. Each scenario's remaining
records form its training pool, split 90/10 into training and validation. Three seeds
are trained per scenario, nine models in total. Because the held-out set
contains structures from all three scenarios, reconstruction quality can be compared both
within and across archives.

\section{Novelty, surrogates, and acquisition}\label{sec:acq}

Whereas GAASP ranking uses within-population novelty $D_i$ [Eq.~\eqref{eq:novelty}],
candidate acquisition uses novelty relative to a reference set $\mathcal T$,
\begin{equation}\label{eq:nu}
\nu(\sig)=\min_{\btau\in\mathcal T}d_H(\sig,\btau),\qquad \bar\nu(\sig)=\frac{1}{|\mathcal T|}\sum_{\btau\in\mathcal T}d_H(\sig,\btau),
\end{equation}
with a threshold $\nu\ge0.10$ applied in the acquisition stages, i.e.\ at least 13 of 128
sites differing from any reference structure.

Generated candidates have no potential-evaluated energy, so screening requires a surrogate.
We use a pair cluster expansion~\cite{Sanchez1984} on symmetrised
species-pair counts of the ideal lattice for shells 1--3 (45 features), fitted by ridge
regression~\cite{Hoerl1970} on the pooled labelled data of all three scenarios with the
held-out as,
\begin{equation}\label{eq:ce}
\Ece(\sig)=b+\sum_{n=1}^{3}\sum_{\alpha\le\beta}J^{(n)}_{\alpha\beta}\,
\frac{1}{N}\!\!\sum_{\langle kl\rangle\in n}\!\!\tfrac12\bigl(\delta_{\sigma_k\alpha}\delta_{\sigma_l\beta}+\delta_{\sigma_k\beta}\delta_{\sigma_l\alpha}\bigr).
\end{equation}
The expansion maps ideal-lattice pair counts onto \emph{relaxed} energies, so each
decoration's relaxation energy is part of what it learns to predict. On the 3000 held-out
structures it achieves $R^2=0.9927$ and RMSE 1.17~meV/atom (0.91, 0.90 and 1.58~meV/atom
within the diversity-aware, energy-only and random subsets); a shells 1--2 variant gives
1.36~meV/atom. It is frozen after fitting and applied identically to all scenarios. Its
resolution supports classification against thresholds of 5 and 10~meV/atom, which is how it
is used, and not the ranking of individual candidates separated by $\sim1$~meV/atom, which
it is not used for.

\section{Benchmark design and performance measures}\label{sec:benchmarks}

To assess whether novelty improves low-energy discovery beyond simply increasing the energy spread, identical initial configurations, energy models, sublattice rules, mutation settings, immigrant schedules, elitism, and trial limits are required. The primary comparison is between energy-only and energy-plus-novelty ranking. A matched computational budget of 9100 configuration records is considered for each sampling strategy, corresponding to generations 0--90 for both GAASP runs and configuration identifiers 0--9099 for the random sampling pool. Following the archive convention, the budget is defined by the total number of configuration records, including repeated configurations, irrespective of the number of interatomic potential evaluations. All three sampling strategies are compared exclusively within this matched budget.
\\

The best energy after $K$ evaluations, its improvement, and the hitting count are
\begin{align}
E_{\rm best}(K)&=\min_{1\le k\le K}E(\sig^{(k)}),\label{eq:bestK}\\
\Delta E_{\rm imp}(K)&=E_{\rm best}(0)-E_{\rm best}(K),\label{eq:improve}\\
K_\delta&=\min\{K:E_{\rm best}(K)\le E_{\rm ref}+\delta\},\label{eq:hitting}
\end{align}
where $E_{\rm ref}$ is the best observed energy across protocols. Runs not reaching a
threshold are right-censored. Diversity is summarized by the mean pairwise distance
$\overline d=2[P(P-1)]^{-1}\sum_{i<j}d_{ij}$ and by counts of distinct symmetry classes, not distinct energies. For the union $\mathcal U(K)$ of unique
evaluated configurations,
\begin{equation}\label{eq:lowunique}
N_{\rm low}(E_c;K)=\sum_{\sig\in\mathcal U(K)}\mathbb I[E(\sig)\le E_c],
\end{equation}
with $E_c$ identical for all algorithms, and each symmetry class counted once at its first
appearance. For the acquisition-rule comparison the statistical unit is the GAASP run, of which one per
rule is available here; differences in Sec.~\ref{sec:res-efficiency} are therefore reported
as descriptive trajectory statistics without run-level inference. For the generative
comparison the unit of replication is the trained VAE seed, and we report per-seed win
counts out of three alongside bootstrap intervals; where surrogate predictions enter a
count, the cluster-expansion error is propagated by resampling every prediction with
Gaussian noise of 1.17~meV/atom. For the measured verification, counts are compared with a
bootstrap~\cite{Efron1979} over candidates and with Fisher's exact test.

\section{Results}\label{sec:results}
\subsection{Comparison of Diversity-aware, Energy-only GAASP with random sampling}\label{sec:res-efficiency}

\begin{figure*}[t]
\centering
\includegraphics[width=0.95\textwidth]{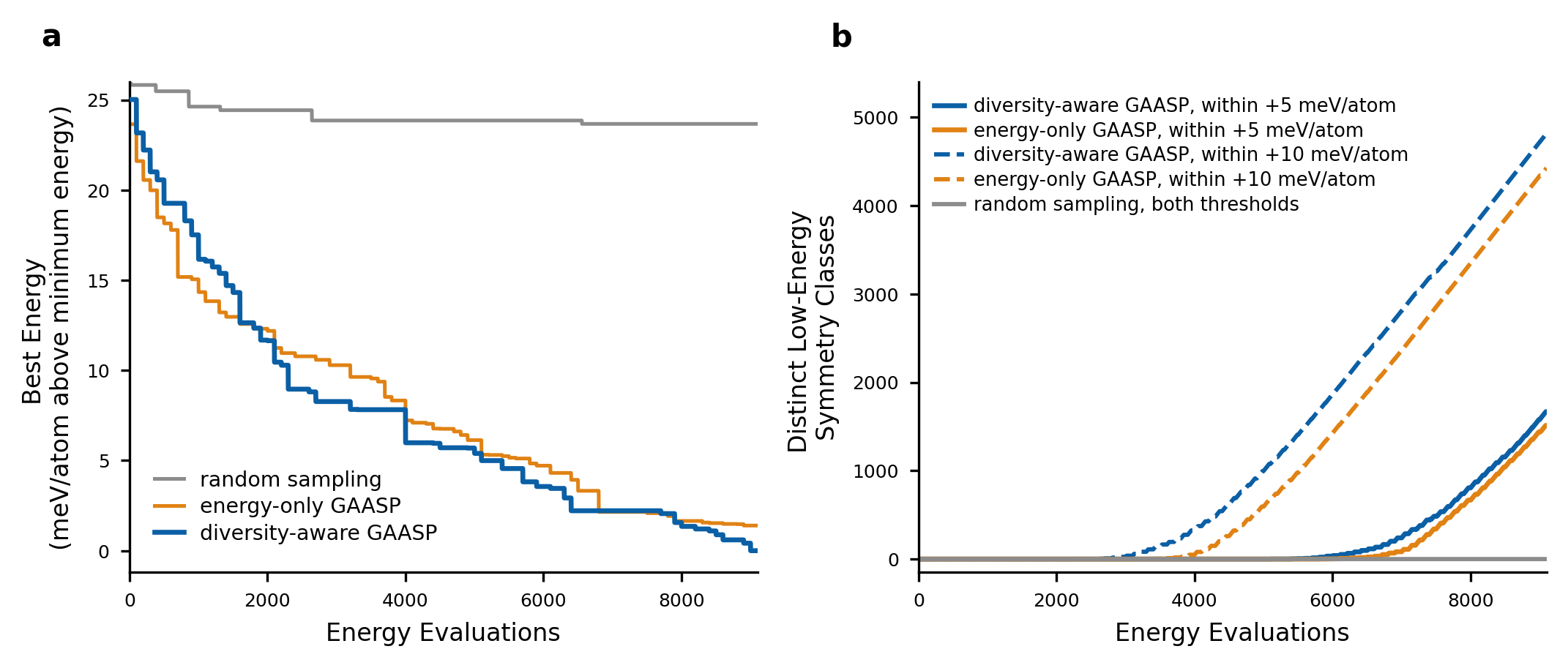}
\caption{\label{fig:efficiency}Matched-budget sampling efficiency. (a) Best energy found
against number of energy evaluations, in meV/atom above $E_{\rm ref}=-11.055504$~eV/atom,
the lowest energy observed in any scenario (attained by the diversity-aware GAASP run). The random sampling stalls at 23.7 meV/atom. 
(b) Cumulative number of distinct symmetry classes within 5 and 10~meV/atom of
$E_{\rm ref}$, each counted once at first appearance. Random sampling contributes none at
either threshold.The diversity-aware GAASP finds ~10\% more distinct minima.}
\end{figure*}

Both GAASP rules separate decisively from random sampling (Fig.~\ref{fig:efficiency},
Table~\ref{tab:efficiency}). After 9100 evaluations the random pool's best configuration is
still 23.7~meV/atom above $E_{\rm ref}$, and its mean energy, $-11.0226$~eV/atom, lies
entirely above the GAASP band ($-11.0446$ and $-11.0444$~eV/atom). Between the two GAASP
rules the margin is smaller but consistent in the regime that matters: diversity-aware
ranking reaches $E_{\rm ref}+10$~meV/atom after 2301 evaluations against 3201 for
energy-only ($1.39\times$ fewer), and $+5$~meV/atom after 5101 against 5801
($1.14\times$). Only the diversity-aware run reaches $+1$~meV/atom within the budget, at
8501 evaluations, and it alone attains $E_{\rm ref}$; the energy-only run ends
1.39~meV/atom higher. In the earliest phase the ordering reverses, with energy-only reaching
$+20$~meV/atom at 301 evaluations against 501. This is the expected signature of
exploitation paying off early and saturating later.

The clearer separation is in how many distinct structures each rule delivers. Counting each
symmetry class once at first appearance [Eq.~\eqref{eq:lowunique}], the diversity-aware run
accumulates 4816 classes within 10~meV/atom of $E_{\rm ref}$ and 1668 within 5~meV/atom,
against 4425 and 1512 for energy-only: 8.8\% and 10.3\% more distinct low-energy structures
for the same number of potential calls. Random sampling contributes none at either
threshold. For any downstream use requiring an ensemble rather than a single ground
state, such as training data, configurational entropy or property statistics, this is the
operative difference.

\begin{table}[t]
\caption{\label{tab:efficiency}Matched-budget summary at $K=9100$ configuration records.
$K_\delta$ values are evaluations to first reach $E_{\rm ref}+\delta$; an entry $>9100$
marks a threshold not reached within the budget of 9100 records.}
\begin{ruledtabular}
\footnotesize
\begin{tabular}{lccc}
 & Diversity-aware & Energy-only & Random \\
\hline
$E_{\rm best}-E_{\rm ref}$ (meV/atom) & 0.00 & 1.39 & 23.67 \\
$\bar E$ (eV/atom) & $-11.0446$ & $-11.0444$ & $-11.0226$ \\
$K_{10}$ & 2301 & 3201 & $>9100$ \\
$K_{5}$  & 5101 & 5801 & $>9100$ \\
$K_{1}$  & 8501 & $>9100$ & $>9100$ \\
Classes $\le E_{\rm ref}+5$~meV & 1668 & 1512 & 0 \\
Classes $\le E_{\rm ref}+10$~meV & 4816 & 4425 & 0 \\
Distinct symmetry classes & 8991 & 9047 & 9100 \\
\end{tabular}
\end{ruledtabular}
\end{table}

\subsection{Atomic-scale Diversity in GAASP (Diversity-Aware and Energy-Only) and Random Sampling}\label{sec:res-csro}

\begin{figure*}[t]
\centering
\includegraphics[width=0.95\textwidth]{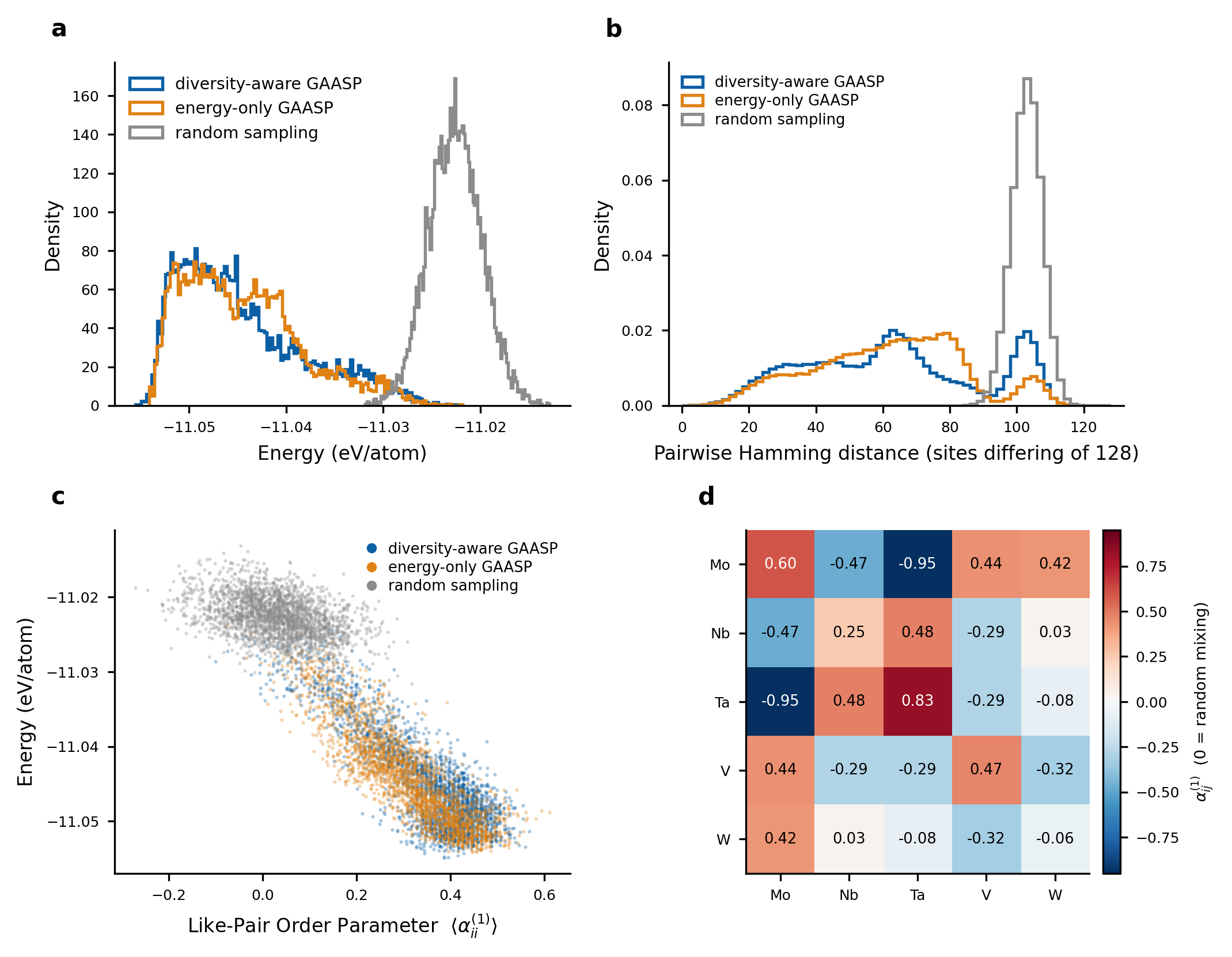}
\caption{\label{fig:csro}What each rule collects. (a) Energy distributions of the three cases (random, diversity-aware GAASP and energy-only GAASP). (b) Pairwise Hamming distances within each ensemble (200{,}000
sampled pairs); 102 of 128 differing sites is the ideal-mixing value. The random sampling maximally spreads, while both GAASP runs concentrates. (c) Like-pair
Warren--Cowley order parameter against energy, 2500 structures per scenario. The data points in the right-end corresponds to more ordered structures and in the bottom shows low-energy structures. (d)
First-shell Warren--Cowley matrix averaged over the 500 lowest-energy structures; negative
values indicate preferred pairing.}
\end{figure*}

The random pool sits at ideal mixing (Fig.~\ref{fig:csro}) with the mean pairwise Hamming distance
102.4 of 128 sites, the value expected for independent composition-matched draws, and
like-pair Warren--Cowley parameters of 0.031 and 0.031 on the first and second shells, i.e.
no short-range order. Both GAASP ensembles are strongly ordered and strongly concentrated:
mean pairwise Hamming distance 62.5 (diversity-aware) and 61.2 (energy-only), first-shell
like-pair order parameter 0.347 and 0.314, second-shell $-0.217$ and $-0.218$. The
diversity-aware ensemble is the more spread of the two on both measures.

The energy of the configuration corresponds to the chemical short-range order. Across the diversity-aware ensemble the
like-pair order parameter correlates with energy at $r=-0.84$ (energy-only, $-0.86$;
random, $-0.41$ over a much narrower range), and the 500 lowest-energy structures show a
specific chemistry rather than generic ordering: strong Mo-Ta affinity
($\alpha^{(1)}=-0.95$), Ta-Ta and Mo-Mo bond depletion ($+0.83$, $+0.60$), and near-random
behaviour for W ($\alpha^{(1)}_{\rm WW}=-0.06$). The same pairing hierarchy, \emph{i.e.,} Mo-Ta
strongest, then Mo-Nb and V-W has been reported for this potential from Monte Carlo
annealing~\cite{Byggmastar2021}, which is an independent corroboration obtained by a different
method. Our amplitudes are smaller because the GAASP ensemble spans a band of partially
ordered states rather than a single annealed configuration. It should be noted that the GAASP searches are
therefore not merely finding lower energies, but they concentrate the archive on a chemically
specific ordering motif that random sampling never visits.

\begin{figure}[t]
\centering
\includegraphics[width=\linewidth]{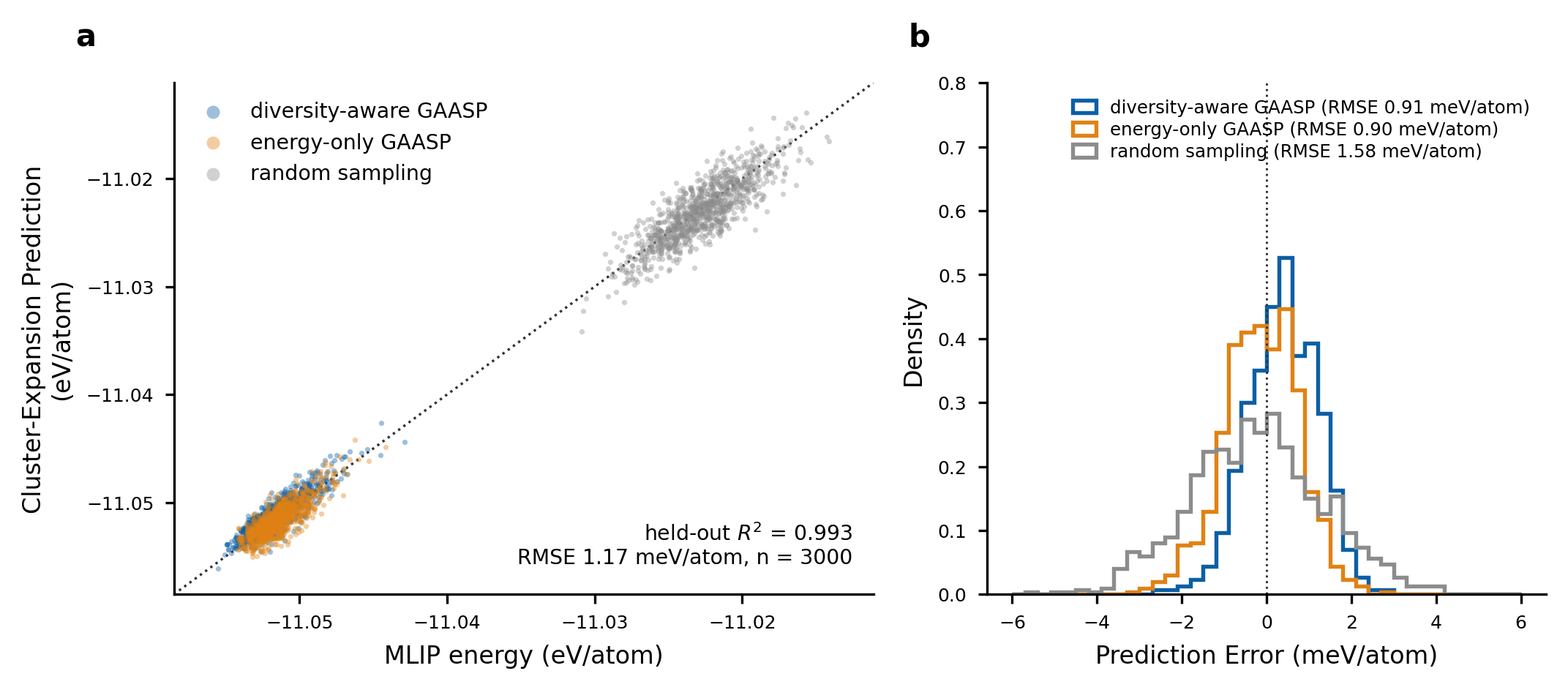}
\caption{\label{fig:ce}Frozen cluster-expansion evaluation showing, (a) Predicted against
potential-evaluated relaxed energy on the 3000-structure held-out set, which no model in
	this work is fitted on, depicting the tracking of MLIP by pair explansion and (b) Error distributions per scenario.}
\end{figure}

Over the 3000 held-out structures, pair counts on shells 1-3 reproduce the potential's
relaxed energies with $R^2=0.9927$ and RMSE 1.17~meV/atom (Fig.~\ref{fig:ce}); shells 1--2
give 1.36~meV/atom. Errors are comparable in all three scenarios (0.91, 0.90 and
1.58~meV/atom) despite the 23~meV/atom gap between the GAASP and random energy bands, so
it can be deduced that the evaluator is not tuned to one regime. That a pair expansion on \emph{ideal-lattice}
occupations predicts relaxed energies this closely indicates that, at fixed composition and
cell, the relaxation energy is itself largely a function of the chemical decoration's pair
statistics.

\subsection{Learnability of Random and GAASP-collected Configurations}\label{sec:res-learnable}

\begin{figure*}[t]
\centering
\includegraphics[width=0.95\textwidth]{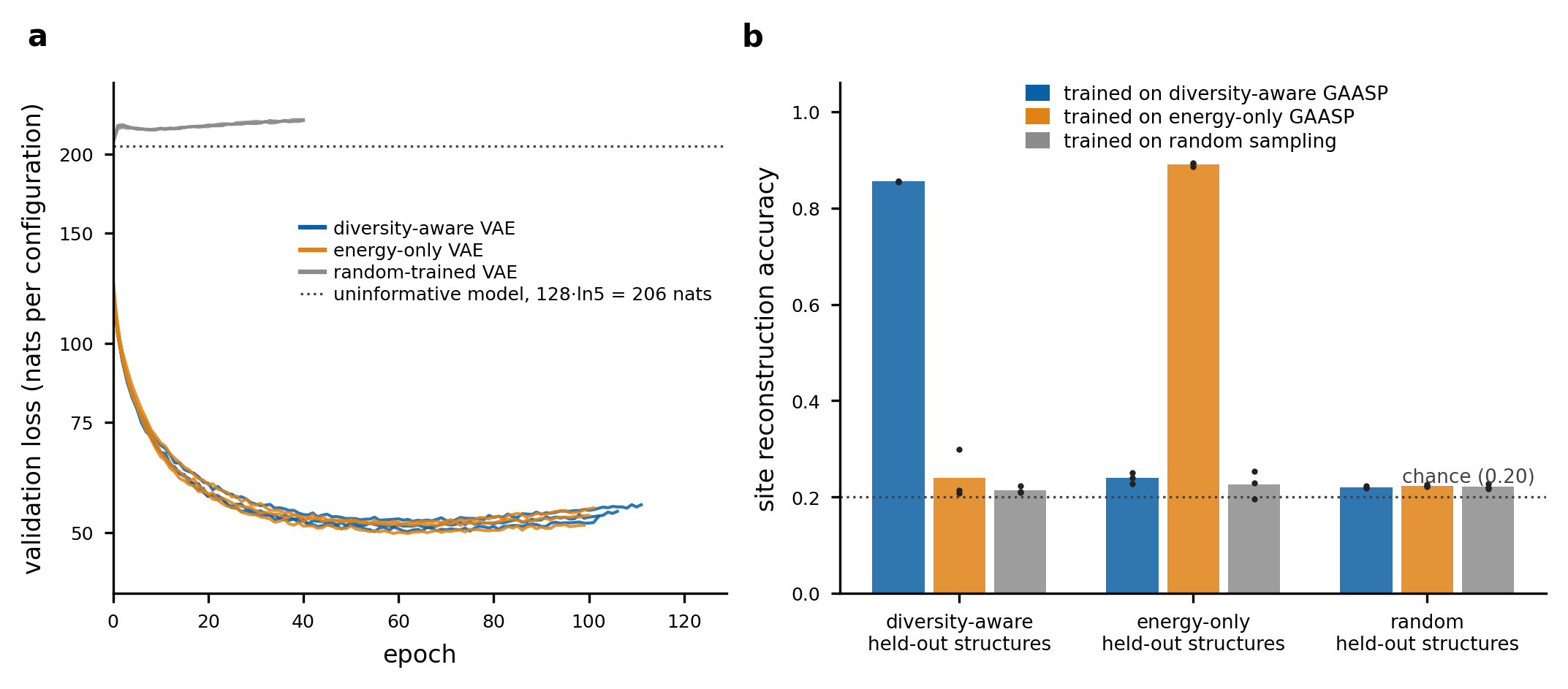}
\caption{\label{fig:vae}Per-scenario VAE training. (a) Validation loss against epoch for
	all nine models; the dotted line is the uninformative value $128\ln5=206$~nats. Note that GAASP data (both scenario) is learnable and (b) Site
reconstruction accuracy on the common held-out set, split by the scenario each test
structure came from; dots are the three seeds, dotted line is chance (0.20), showing each model reconstructing its own scenario only.}
\end{figure*}

Training the same VAE on each archive exposes the sharpest difference in this study
(Fig.~\ref{fig:vae}). Models trained on the random pool stall at a validation loss of
205.7~nats against the uninformative $128\ln5=206.0$~nats, and their site reconstruction
accuracy on held-out structures is 0.222 against a chance level of 0.20: a uniformly
sampled archive of this size contains no learnable structure, because nothing in it is
correlated. Models trained on GAASP archives reach validation losses near 50~nats and
reconstruct held-out structures from their own scenario at 0.855 (diversity-aware) and
0.891 (energy-only) site accuracy, with composition-exact decoding giving the same values
to within 0.001.

The higher reconstruction score of the energy-only models is a statement about their data,
not their quality: an archive concentrated in fewer basins is easier to reproduce. The
cross-scenario entries futher substaintiates our claim. A diversity-aware-trained model reconstructs
energy-only structures at 0.240, and an energy-only-trained model reconstructs
diversity-aware structures at 0.240, both at chance. Two searches with the same potential,
the same cell and the same composition, differing only in the ranking step of
Eq.~\eqref{eq:score}, produce archives that are mutually unlearnable. Each run has locked
into its own region of configurational space, and no model trained on one can generalise
to other.

\subsection{Comparison of GAASP and random latent spaces for energy encoding}\label{sec:res-latent}

\begin{figure*}[t]
\centering
\includegraphics[width=0.95\textwidth]{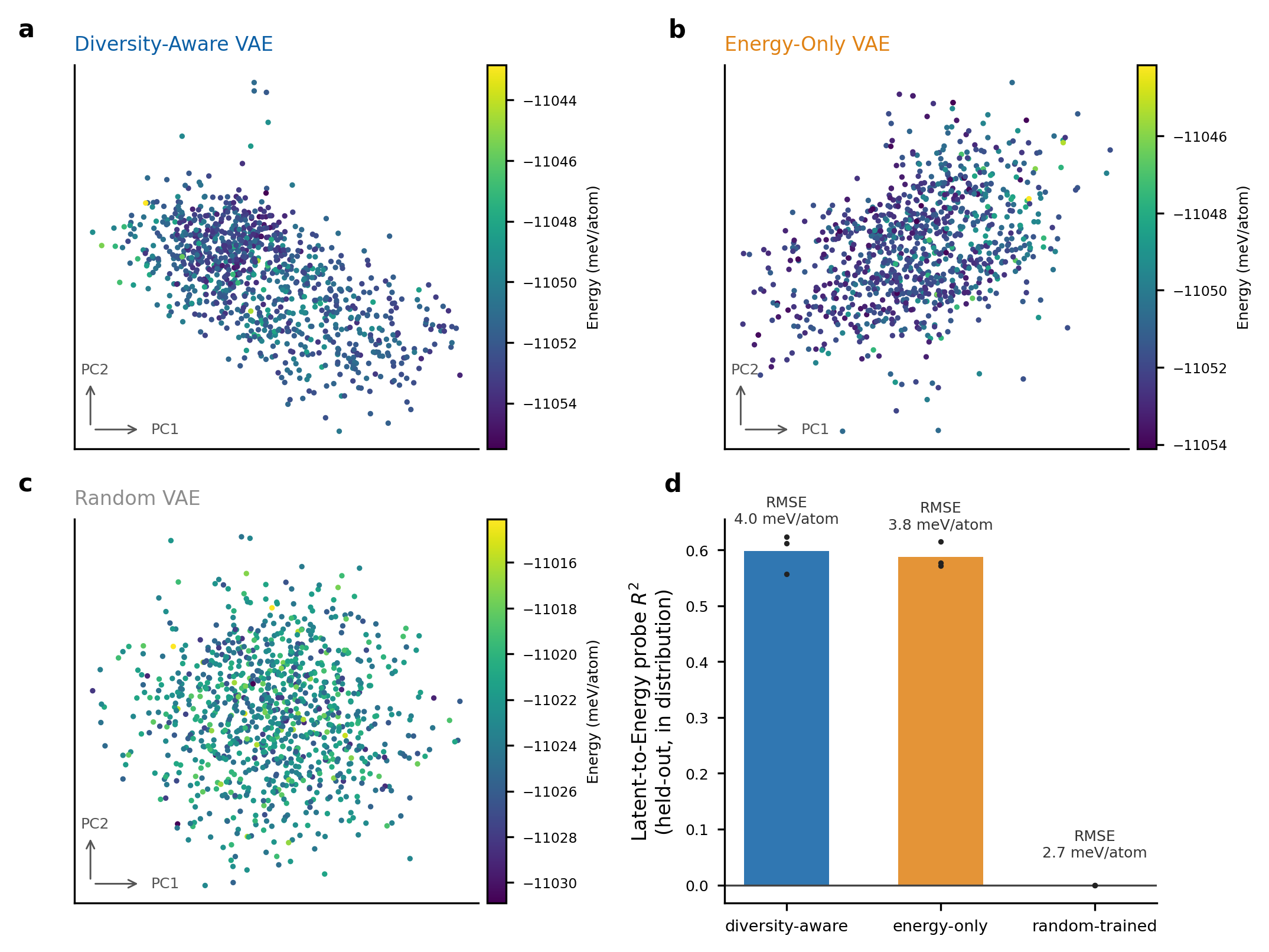}
\caption{\label{fig:latent}Latent-space organisation. (a)--(c) Held-out structures
projected on each model's own first two latent principal axes, coloured by energy; colour
scales are per panel. (d) $R^2$ of a ridge probe from latent means to energy per atom,
	fitted and evaluated in distribution; three seeds per bar. Note that only GAASP variants (Diversity-aware and Energy-only) carry energy.}
\end{figure*}

A ridge probe from the 16-dimensional latent means to energy per atom, fitted and evaluated
within each model's own distribution, explains 60\% of the energy variance for
diversity-aware models (RMSE 4.0~meV/atom against a target spread of 6.3) and 59\% for
energy-only models (3.8 against 5.8) (Fig.~\ref{fig:latent}). For random-trained models the
probe explains nothing ($R^2=-0.001$; its RMSE of 2.71~meV/atom is exactly the target
standard deviation). Energy is thus a smooth coordinate of the GAASP latent manifolds and
absent from the random one. However, the probes do not extrapolate, \emph{i.e.,} fitted on
generations 0-80 and applied to generations 81-90, where the energy distribution has
shifted downward, they give negative $R^2$ and the random-trained models use all 16
latent dimensions without structure, whereas GAASP-trained models leave about five
dimensions inactive, consistent with a lower-dimensional manifold.

\subsection{Comparison of diversity-aware and energy-only data for generative model development}\label{sec:res-generative}

\begin{figure*}[t]
\centering
\includegraphics[width=0.95\textwidth]{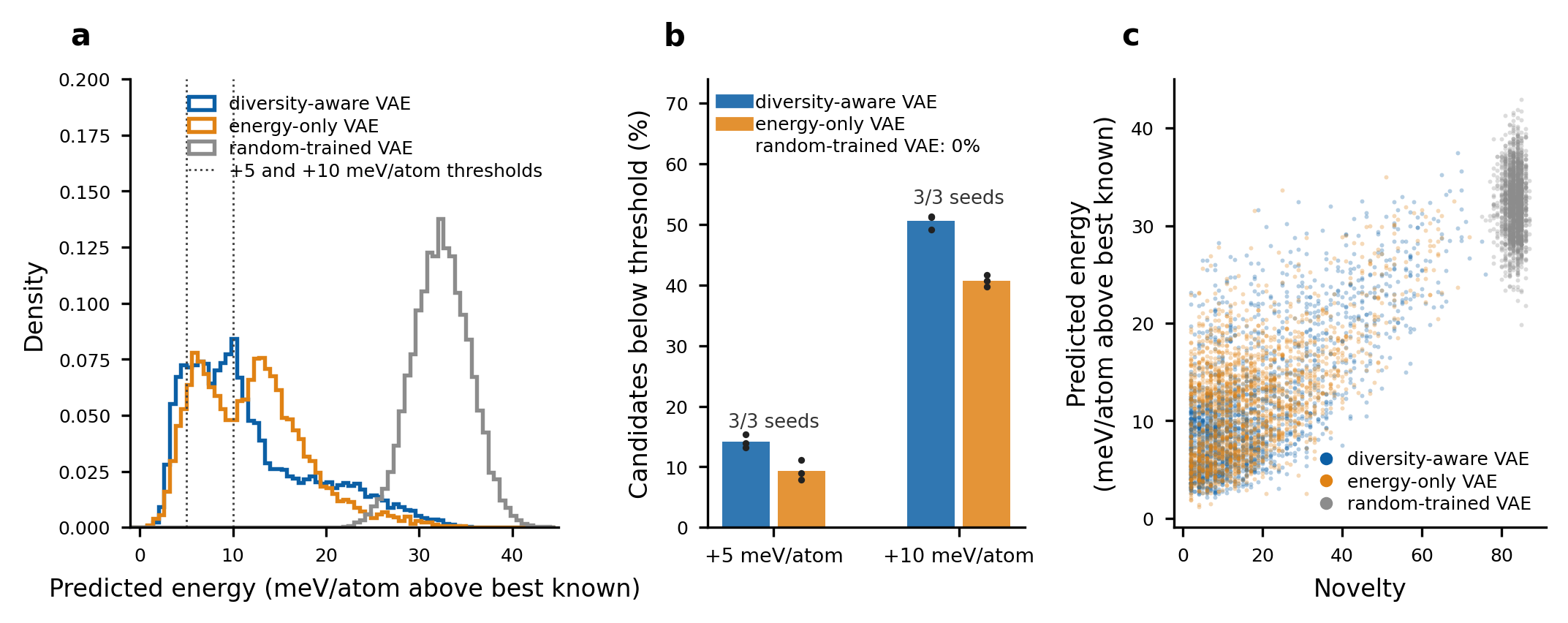}
\caption{\label{fig:generative}Generative benchmark under matched sampling. 4000 prior
draws per model, decoded to exact composition and deduplicated against the training pool.
(a) Predicted energy distributions, (b) Percentage of candidates within 5 and 10~meV/atom
	of $E_{\rm ref}$; dots are seeds. Diversity-aware GAASP yields more candidates below threshold and (c) Predicted energy against novelty (defined as sites differing from nearest training structures). Energies are
cluster-expansion predictions.}
\end{figure*}

Under matched prior sampling (4000 draws per model), composition-exact decoding,
deduplication against the training pool, the yield of low-energy candidates orders as the
acquisition rules do (Fig.~\ref{fig:generative}). Within 5~meV/atom of $E_{\rm ref}$ the
diversity-aware models deliver 14.1\% of their candidates against 9.3\% for energy-only and
0.0\% for random-trained; within 10~meV/atom, 50.5\% against 40.7\% and 0.0\%. The
diversity-aware model wins in three of three seeds at both thresholds, and the gap survives
propagation of the evaluator's error: resampling every prediction with 1.17~meV/atom noise
gives a 95\% interval of $+3.5$ to $+4.6$ percentage points at the 5~meV/atom threshold and
$+8.8$ to $+9.9$ at 10~meV/atom.

The improved low-energy discovery achieved by diversity-aware models is accompanied by greater configurational novelty and diversity. Candidates generated by diversity-aware models exhibit a larger mean Hamming distance from their nearest training configuration (17.9 sites compared with 17.0 sites) and greater within-batch diversity, as indicated by the mean pairwise Hamming distance (59.1 sites compared with 57.4 sites). Both trends are consistent across all three random seeds. However, energy-only models achieve a higher success rate at the 20~meV/atom threshold (91.5\% compared with 84.6\%), reflecting their narrower energy distribution and lower propensity to generate configurations at either extreme of the energy spectrum. Models trained on randomly sampled configurations exhibit the highest configurational novelty, with a mean Hamming distance of 83.3 sites from the nearest training configuration. Nevertheless, none of their generated candidates lies within 10~meV/atom of the reference energy, demonstrating that configurational novelty alone is insufficient for effective low-energy discovery.

\subsection{Low-Energy Discovery Verification}\label{sec:res-discovery}

\begin{figure*}[t]
\centering
\includegraphics[width=0.95\textwidth]{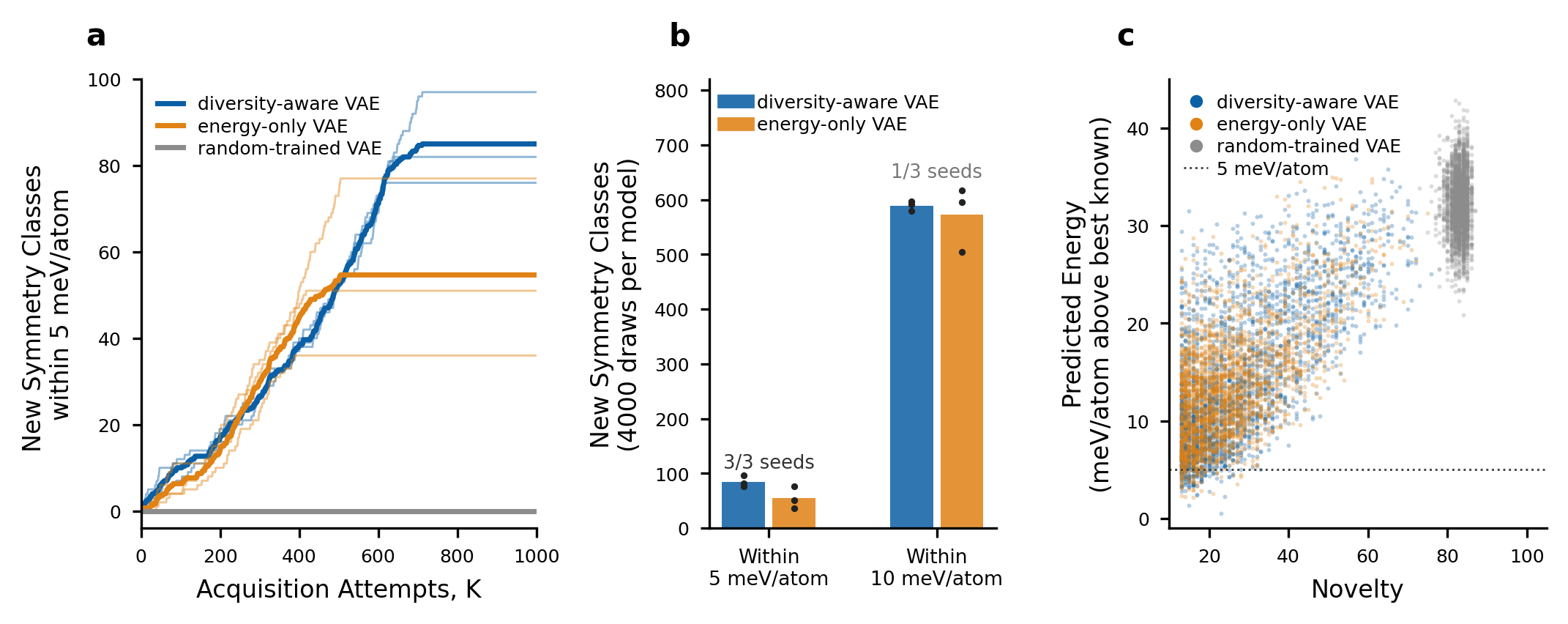}
\caption{\label{fig:discovery}Predicted discovery of new low-energy symmetry classes.
(a) Distinct new classes within 5~meV/atom against acquisition attempts, candidates ranked
by predicted energy with thin lines represent individual random seeds, while thick lines represent the corresponding averages across all seeds. (b) Totals over 4000
draws at the 5 and 10~meV/atom thresholds; dots represent seeds, (c) Predicted energy against
novelty for new classes only. The novelty here is defined on the basis of new sites different from the archieved structures.}
\end{figure*}

The preceding comparison counts candidates only. However, the question for a structure search is whether
the proposals are \emph{new} and whether they survive relaxation. A candidate counts as a
discovery when its symmetry class is absent from the union of all three archives and
$\nu\ge0.10$. Almost every draw is structurally new (92.1\%, 93.9\% and 100\% of draws for
the diversity-aware, energy-only and random-trained models). So, the novelty alone does not
discriminate between archives. Low-energy novelty does by ranking candidates by the frozen
cluster expansion, the diversity-aware model yields 85.0 distinct new symmetry classes
within 5~meV/atom per 4000 draws against 54.7 for energy-only (three of three seeds),
reaches its first qualifying candidate after 1.7 acquisition attempts against 15.3, and
attains a larger energy--novelty hypervolume (0.162 against 0.146). At the looser
10~meV/atom threshold the two GAASP-trained models are not distinguishable (589 against
573 classes, one of three seeds), so the advantage is specific to the strictest energy
window (Fig.~\ref{fig:discovery}).

\begin{figure*}[t]
\centering
\includegraphics[width=0.95\textwidth]{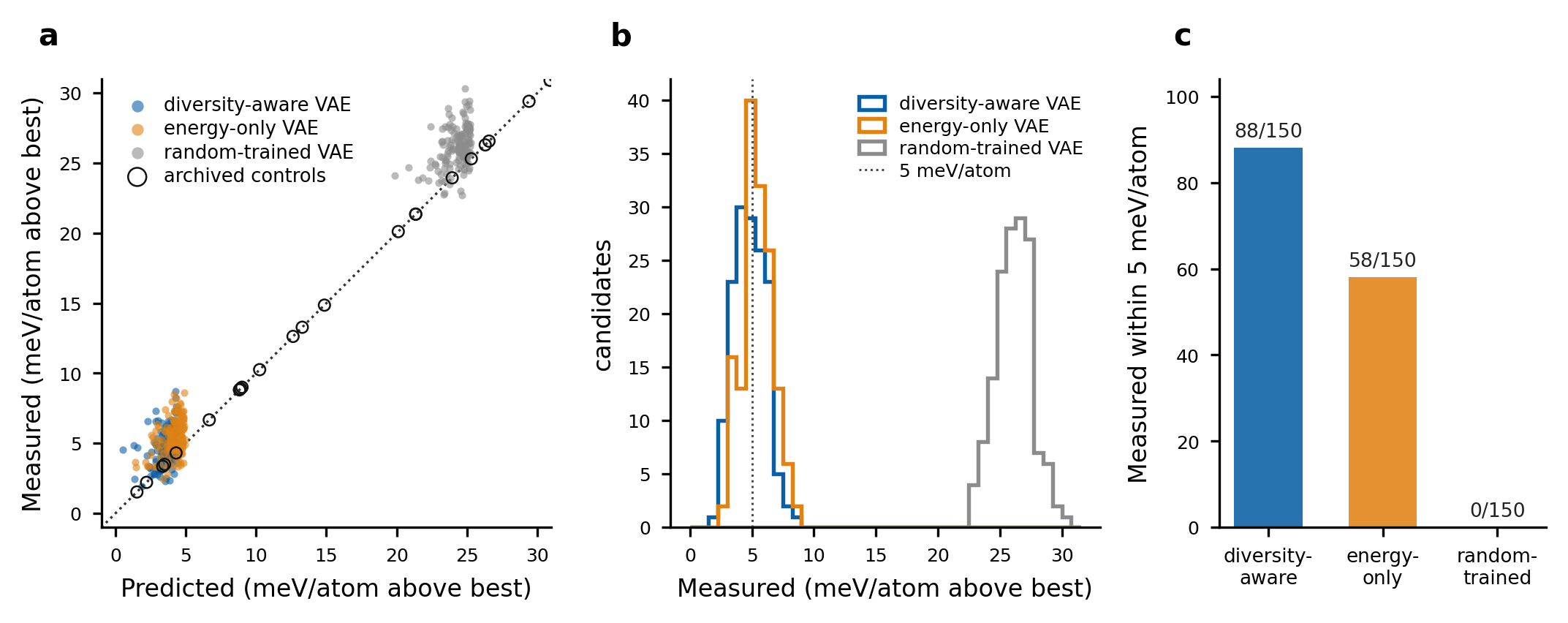}
\caption{\label{fig:verified}Direct tabGAP verification of the proposals. (a) Predicted
against measured relaxed energy for the 450 proposals; open circles are the 30 archived
controls, which fall on the diagonal to 0.004~meV/atom. (b) Measured energy distributions.
(c) Proposals confirmed within 5~meV/atom of $E_{\rm ref}$, with the bootstrap interval on
the diversity-aware minus energy-only difference.}
\end{figure*}

These proposals were then relaxed directly. The 150 lowest-predicted proposals of each
model, 450 structures, were evaluated with tabGAP under the same two-stage relaxation
protocol used to build the archive, together with 30 archived structures as positive
controls. The
controls reproduce their archived energies to 0.004~meV/atom, confirming that the new
evaluations and the archive lie on one scale. Measured outcomes
(Table~\ref{tab:discovery}, Fig.~\ref{fig:verified}) confirm the predicted ordering: 88 of
150 diversity-aware proposals relax to within 5~meV/atom of $E_{\rm ref}$ against 58 of 150
for energy-only, a difference of $+20.0$ percentage points (bootstrap 95\% interval
$[+8.7,+31.3]$; Fisher exact $p=7.8\times10^{-4}$), and the deepest confirmed proposal is
1.92~meV/atom above $E_{\rm ref}$, from the diversity-aware model. Every one of the 300
GAASP-trained proposals relaxes to within 10~meV/atom; none of the 150 random-trained
proposals reaches even that, their deepest being 22.69~meV/atom above $E_{\rm ref}$ and
their mean 26.17~meV/atom. No proposal from any model falls below the best archived
structure, which bounds these generative models as interpolators within the basins their
archive sampled rather than as extensions of the search.

On these out-of-distribution structures the cluster expansion predicts the relaxed energy
with RMSE 1.72, 1.76 and 2.72~meV/atom and a bias of $-1.22$, $-1.32$ and $-2.31$~meV/atom
for the three arms: slightly optimistic, but preserving the threshold counts it was used
for. Its correlation with measured energy \emph{within} a selected set is weak (Spearman
$\approx0.35$--$0.44$), because the selected candidates span only a few meV/atom;
individual candidate ranks at that scale are not resolved by the surrogate, and only the
threshold statistics should be read from it.

\begin{table*}[t]
\caption{\label{tab:discovery}Discovery benchmark for VAEs trained on the three
matched-budget archives. Predicted columns are means over three training seeds, 4000 prior
draws per model; a discovery is a symmetry class absent from every archive with
$\nu\ge0.10$. Measured columns are tabGAP relaxations of the 150 lowest-predicted proposals
of each model, with 30 archived controls reproduced to 0.004~meV/atom. Energies are
relative to $E_{\rm ref}$.}
\begin{ruledtabular}
\begin{tabular}{lcccccc}
 & \multicolumn{3}{c}{predicted (per 4000 draws)} & \multicolumn{3}{c}{measured (relaxed)} \\
Training archive & new-class & $N_{\rm new}$ & HV & within & within & deepest \\
 & fraction & ($\le5$~meV) & (top 250) & $5$~meV & $10$~meV & (meV) \\
\hline
Diversity-aware GAASP & 0.921 & 85.0 & 0.162 & 88/150 & 150/150 & 1.92 \\
Energy-only GAASP     & 0.939 & 54.7 & 0.146 & 58/150 & 150/150 & 2.46 \\
Random sampling       & 1.000 & 0    & 0.003 & 0/150  & 0/150   & 22.69 \\
\end{tabular}
\end{ruledtabular}
\end{table*}

\section{Discussion}\label{sec:discussion}

The efficiency gain from a diversity aware GAASP during the low-energy structure search requires
$1.39\times$ fewer evaluations to 10~meV/atom and roughly 10\% more distinct low-energy
classes, in comparison with energy-only GAASP. The effect on the resulting dataset is larger and qualitatively different. The
same diversity term produces an archive on which a generative model yields 1.5 times as
many confirmed near-optimal structures per sample, with higher novelty and higher diversity
at the same time.

The mutual unlearnability of the two GAASP archives (Sec.~\ref{sec:res-learnable}) is the
mechanism. A genetic search is a strongly path-dependent sampler; what it leaves behind is
not a sample of the low-energy manifold but a sample of the basins its population happened
to occupy. An acquisition rule that penalises similarity widens that occupancy, and the
widening is inherited by every model trained downstream. On this basis, the diversity term
is better described as a data-collection policy than as a search heuristic, and should be
evaluated on the archives it produces as much as on the minima it reaches. The future work will explore this direction.
\\
In the present investigation, a uniform archive of 9100 structures carries no learnable
signal whatsoever.  A VAE trained on it reproduces its prior, its latent space encodes no
energy information, and 150 of its best proposals, selected and relaxed exactly like the
others, fail to reach even 10~meV/atom of the reference. So, studies that train generative
models on randomly decorated supercells should check the uninformative-loss value
$N\ln M$ before interpreting their reconstruction numbers.
\\
An important observation is that none of the configurations proposed by the nine models exhibits an energy lower than that of the lowest-energy structure in the archive. This finding is confirmed through direct atomistic relaxation and therefore cannot be attributed solely to the limitations of the surrogate energy model. Prior sampling of a VAE trained on a configurational search archive reproduces the energetic characteristics of the training data without extending the lower-energy boundary explored by the original search. Further discovery of lower-energy configurations may require explicit energy-guided optimization within the latent space using gradient-based methods, Bayesian optimization coupled with an energy model, or an iterative generation, evaluation, and retraining framework. The methodology described in Sec.~\ref{sec:acq} provides a natural starting point for implementing such strategies, which will be explored in the future investigations.
\\
It should be noted that neither GAASP nor VAE-based acquisition is an equilibrium Monte Carlo method. Adaptive
mutation, rank-weighted selection, elitism, windowed novelty, annealed acceptance and
learned proposal distributions mean that sampled frequencies are not proportional to
$\exp[-E(\sig)/k_{\rm B}T]$, and population averages are not thermodynamic ensemble
averages without reweighting. The best observed configuration under a given potential and
finite cell is not automatically the macroscopic ground state. However, the present approach can be starting point for finding the thermodymanic ground-state.

\section{Conclusions}\label{sec:conclusions}
On a fixed 128-site MoNbTaVW cell under a matched budget of 9100 MLIP evaluations,
diversity-aware GAASP ranking reaches low energies sooner than energy-only ranking
($1.39\times$ fewer evaluations to 10~meV/atom above the best observed structure) and
collects roughly 10\% more distinct low-energy symmetry classes, while uniform random
sampling never comes within 23.7~meV/atom. The more consequential effect is downstream, an
identical categorical VAE trained on each archive inherits its acquisition rule. The
randomly sampled archive is unlearnable at the uninformative limit; the two GAASP archives
are learnable but mutually unlearnable, each search having locked into its own region of
configurational space. Prior sampling with composition-exact decoding then yields, from the
diversity-aware archive, 88 of 150 proposals that relax to within 5~meV/atom of the best
observed structure against 58 of 150 from the energy-only archive and none of 150 from the
random-trained model, as confirmed by direct relaxation against archived controls reproduced
to 0.004~meV/atom. No proposal from any model improves on the best archived structure,
locating the value of these generative models in dense coverage of known low-energy basins
rather than in extending the search. A diversity term in a structure search should
therefore be assessed not only by the minima it reaches but by the dataset it leaves
behind.

\begin{acknowledgments}
The authors gratefully acknowledge the computational resources
provided by the PARAM Shivay supercomputing facility at the
Indian Institute of Technology (BHU), Varanasi, established
under the National Supercomputing Mission (NSM), Government
of India. 
During the preparation of this work the authors used SciSpace and Claude Science in order to search literature, correct grammar and revise language.
After using this tool/service, the authors reviewed and edited the
content as needed and takes full responsibility for the content of the
published article.
\end{acknowledgments}

\section*{Data availability}
The data can be shared on the reasonable request to authors.
\clearpage
\appendix

\section{GAASP algorithmic sequence}\label{app:alg}
At each generation, GAASP (1) selects ranked parent indices; (2) copies two independent
parent occupation vectors; (3) applies adaptive swaps within eligible sublattices;
(4) periodically reshuffles the second candidate; (5) evaluates both candidates with the
same energy workflow; (6) accepts them via Eq.~\eqref{eq:accept}; (7) collects up to $P$
members under the bounded pair budget; (8) reinserts the best-ever configuration if needed;
(9) ranks the population by $E_i$ or Eq.~\eqref{eq:score}, placing the minimum-energy
member first; and (10) writes consistent energy, occupation and coordinate checkpoints. The
ranked checkpoint energy file and occupation list are authoritative for restart.

\end{document}